\documentclass[11pt,a4paper]{article}
\usepackage[vmargin=18.2mm,hmargin=17.3mm,footskip=9.2mm]{geometry}
\usepackage[T1]{fontenc}
\usepackage{newtxtext,newtxmath}
\usepackage{microtype}
\usepackage{graphicx}
\usepackage{titlesec}
\usepackage{caption}
\usepackage[section]{placeins}
\usepackage{needspace}
\usepackage{enumitem}
\setlist[itemize]{leftmargin=1.5em,topsep=5pt,partopsep=0pt,parsep=0pt}
\usepackage{cite}

\usepackage{url}
\usepackage[pdfusetitle,hidelinks]{hyperref}

\title{Recent Advances in Center-Fed Pinching-Antenna Systems for 6G Wireless Networks}
\author{Xu Gan and Yuanwei Liu}
\date{}
\hypersetup{pdfsubject={Invited Paper}}

\renewcommand{\thesection}{\Roman{section}}
\renewcommand{\thesubsection}{\Alph{subsection}}
\titleformat{\section}{\large\bfseries}{\thesection.}{0.5em}{}
\titlespacing*{\section}{0pt}{10.8pt plus 2pt}{3.8pt}
\titleformat{\subsection}{\normalsize\bfseries}{\thesubsection.}{0.45em}{}
\titlespacing*{\subsection}{0pt}{7.0pt plus 1pt}{2.4pt}
\let\oldthebibliography\thebibliography
\renewcommand{\thebibliography}[1]{%
  \oldthebibliography{#1}%
  \setlength{\itemsep}{1.9pt}%
  \setlength{\parskip}{0pt}%
}

\renewenvironment{abstract}
  {\par\noindent\textbf{\abstractname.}\enspace\ignorespaces}
  {\par}

\makeatletter
\renewcommand{\maketitle}{%
  \begin{center}
    \parbox{0.89\linewidth}{\centering\LARGE\bfseries\@title\par}\par
    \vspace{7pt}
    {\large\itshape (Invited Paper)\par}
    \vspace{9pt}
    {\large\@author\par}
    \vspace{3pt}
    {\small Department of Electrical and Computer Engineering, The University of Hong Kong, Hong Kong\par}
  \end{center}
  \vspace{4pt}%
}
\makeatother

\begin{document}
\maketitle

\begin{abstract}
Delivering ubiquitous, high-rate connectivity in sixth-generation (6G) wireless networks is prompting a fundamental rethinking of antenna architectures. Among emerging flexible-antenna paradigms, pinching-antenna systems (PASS) turn a low-loss dielectric waveguide into a reconfigurable access line, using small dielectric elements coupled along the guide to provide strong wireless coverage directly near users. However, despite this coverage advantage, conventional end-fed PASS supports only a single spatial stream per waveguide, preventing it from serving multiple users with independent data streams unless multiple waveguides are deployed. To overcome this limitation, center-fed pinching-antenna systems (C-PASS) reconfigure the waveguide feeding architecture through interior bidirectional wave injection. This design allows separate antenna groups to radiate distinct signal combinations, unlocking multi-stream spatial multiplexing on a single continuous waveguide. As such, C-PASS represents a promising candidate for scalable, high-capacity multiuser communications. In this article, we review the principles, key enablers, performance highlights, and future outlook of C-PASS for 6G wireless networks.
\end{abstract}

\section{Roadmap: From Fixed 6G Arrays to Waveguide-Fed Pinching Antennas}

As wireless networks evolve toward sixth-generation (6G) systems, antenna architectures are shifting from static arrays toward increasingly flexible and reconfigurable designs to meet demanding capacity and coverage targets. Conventional co-located massive multiple-input multiple-output (MIMO) arrays significantly enhance beamforming gain and spectral efficiency, but their antennas remain anchored at fixed base-station sites, and scaling up array size generally entails higher radio-frequency (RF) front-end power and hardware cost. To introduce greater spatial adaptability, reconfigurable intelligent surfaces can passively reshape wireless propagation paths with low power consumption~\cite{wu_ris}, while movable and fluid antennas dynamically reposition radiating elements, typically within localized, wavelength-scale transceiver apertures~\cite{zhu_ma}. Although each paradigm enhances wireless performance in specific scenarios, extending active antenna reconfiguration across large, meter-scale service areas remains a key challenge.

Pinching-antenna systems (PASS) bridge this gap by scaling physical antenna reconfiguration from wavelength-scale apertures to tens of meters along a dielectric waveguide. Specifically, a low-loss dielectric waveguide carries high-frequency signals across the coverage area, while small dielectric elements coupled onto the guide, known as pinching antennas (PAs), radiate close to target users at flexible locations. First demonstrated by NTT DOCOMO in 2021 and documented in 2022~\cite{docomo,docomojournal}, this concept was vividly illustrated in a 60~GHz video experiment: placing a shielding plate between a PA and a receiver blanked the screen, whereas pinching another element onto an unobstructed point along the waveguide promptly restored the video link~\cite{docomojournal}. Motivated by this proof of concept, subsequent studies have rapidly advanced PASS channel modeling, antenna placement algorithms, and multiple-access designs~\cite{ding_pass,overview,survey}.

Despite this rapid progress, most existing PASS studies focus primarily on optimizing the \emph{output radiation interface} while retaining a conventional end-fed waveguide structure. Although placing PAs close to users effectively establishes strong line-of-sight (LoS) links, feeding a single-mode waveguide solely from one end forces all injected waves along the same forward path, fundamentally limiting each waveguide to a single spatial degree of freedom ($\mathrm{DoF} = 1$)~\cite{original}. Supporting multiuser spatial multiplexing in conventional PASS therefore relies on multiple parallel waveguides or segmented feeding structures~\cite{overview,survey}, which increases cabling footprint and hardware complexity. Center-fed pinching-antenna systems (C-PASS) open a new dimension in the PASS roadmap by instead reconfiguring the \emph{input feeding interface}, relocating RF feed ports into the waveguide interior for bidirectional wave injection~\cite{original,generalized,protocols}.

\section{New Concept: Center-Fed Pinching-Antenna Systems}

\begin{figure}[!ht]
  \centering
  \includegraphics[width=0.95\linewidth]{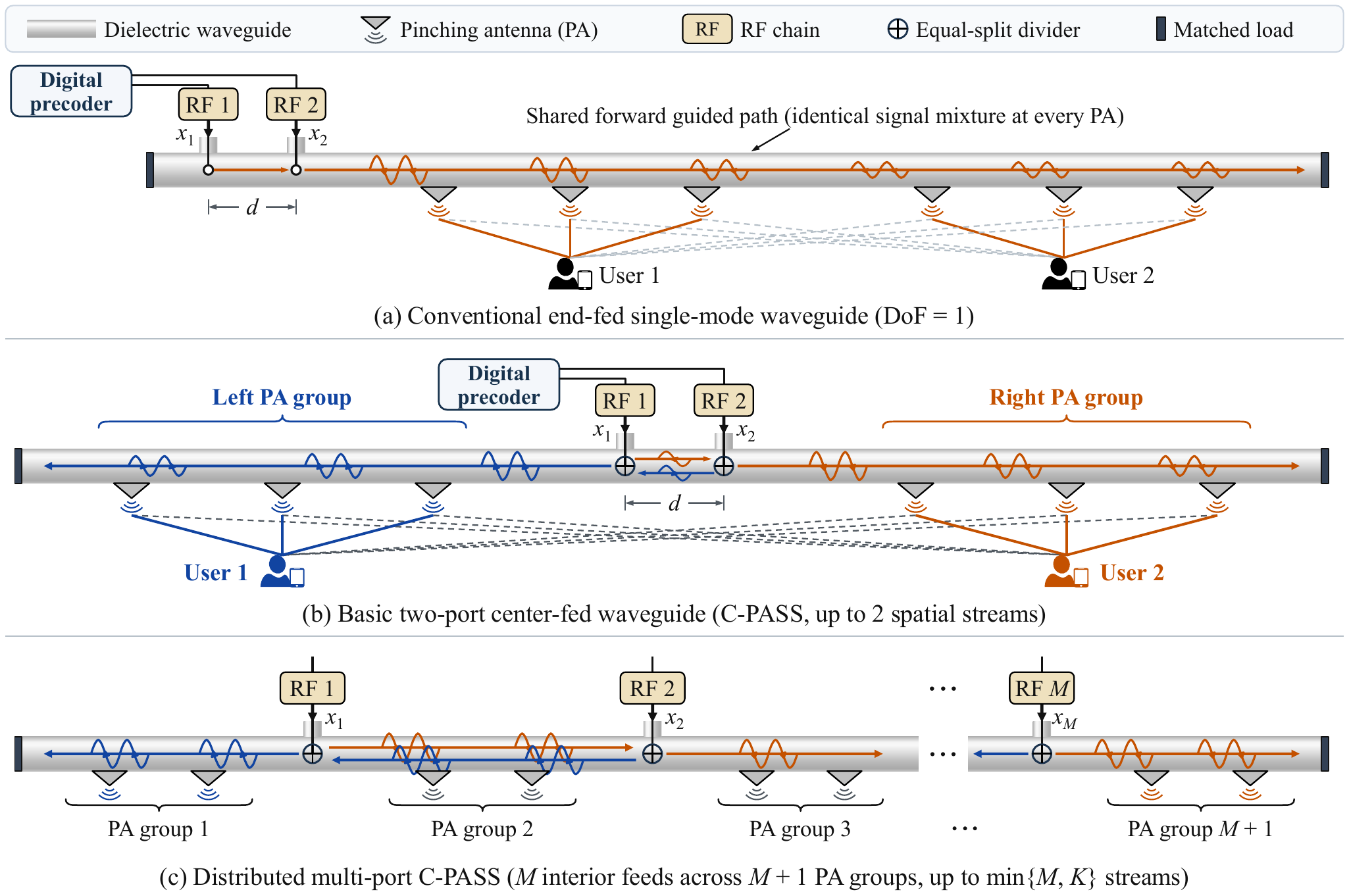}
  \caption{Evolution of PASS waveguide feeding architectures: (a) conventional end-fed single-mode waveguide with upstream inputs sharing one forward guided path ($\mathrm{DoF} = 1$); (b) basic two-port center-fed waveguide (C-PASS) launching bidirectional waves toward left and right PA groups (up to two spatial streams); (c) distributed multi-port C-PASS interleaving $M$ interior feed ports across $M+1$ PA groups (up to $\min\{M,K\}$ spatial streams). Adapted from~\cite{original,generalized}.}
  \label{fig:architecture}
\end{figure}

The core idea of C-PASS is straightforward: instead of feeding all RF signals from one end of a waveguide, feed ports are placed inside the waveguide between groups of PAs to launch waves in opposite directions (Fig.~\ref{fig:architecture}). To see this mechanism intuitively, consider serving two users with two RF port signals, $x_1$ and $x_2$, produced by a baseband digital precoder, as shown in Fig.~\ref{fig:architecture}(a) and~(b). Delivering two independent data streams simultaneously requires separate PA groups to radiate distinct, linearly independent combinations of $x_1$ and $x_2$. In the conventional end-fed layout of Fig.~\ref{fig:architecture}(a), both ports sit at the same end at spacing $d$ and send waves in the same direction. Every PA lies beyond both ports, so the wave from port~1 always travels the same extra distance $d$ relative to port~2. From port~2 onward, both signals share one forward path along the matched single-mode guide, maintaining the same relative phase and amplitude ratio at every radiator. Even with two independent RF chains, every PA thus radiates a scaled copy of the same combined signal, limiting the end-fed waveguide to a single spatial stream ($\mathrm{DoF} = 1$)~\cite{original}.

In contrast, C-PASS breaks this shared-path bottleneck by placing the two feed ports between a left PA group and a right PA group, as shown in Fig.~\ref{fig:architecture}(b)~\cite{original}. Because each port launches waves outward in opposite directions, the relative travel distance reverses across the two sides: port~1 lies closer to every PA on the left by $d$, whereas port~2 lies closer to every PA on the right by $d$. Consequently, the relative phase shift between $x_1$ and $x_2$ takes opposite signs on the left and right branches, allowing the two PA groups to radiate distinct signal combinations rather than identical copies. Note that \emph{center-fed} here denotes topological placement between PA groups rather than strict midpoint symmetry, so the feed ports can sit off-center near an existing building cable riser.

Even with simple, equal-split bidirectional power dividers on a lossless waveguide, this opposite-sign phase shift enables the left and right PA groups to radiate linearly independent combinations of $x_1$ and $x_2$ (guided rank~$2$) for almost any port spacing~\cite{original}. The only exception occurs when the port spacing is an integer multiple of half a guided wavelength $\lambda_g$, causing both branches to share the same relative phase and collapse back to an identical mixture. Provided such degenerate spacings are avoided and the two users observe distinguishable wireless paths from the two PA groups, a single continuous waveguide supports two concurrent spatial streams~\cite{original}.

\needspace{3\baselineskip}
Scaling beyond two streams to serve more users on the same waveguide requires a further architectural step. Simply clustering $M > 2$ feed ports inside one central gap still launches waves along only two outward branches (left and right), capping the waveguide at two spatial streams ($\mathrm{DoF} \le 2$). To support higher spatial multiplexing, the distributed C-PASS architecture in Fig.~\ref{fig:architecture}(c) interleaves $M$ interior feed ports across $M+1$ PA groups along the guide~\cite{generalized}. Each PA group is then excited by waves arriving from flanking ports on both sides over distinct propagation paths, enabling separate groups to radiate linearly independent signal combinations. Consequently, spatial multiplexing for $K$ single-antenna users scales up to $\min\{M, K\}$ concurrent streams on one continuous waveguide, while the interleaved ports also shorten the guided distance to nearby PAs~\cite{generalized}. Along the guide, successive PAs extract power progressively from the traveling wave~\cite{powermodel,modeling}, and matched loads terminate both ends to absorb residual power and suppress reflections.

\section{Key Enablers: Operating Protocols and Low-Complexity Feeding}

Implementing C-PASS in practice involves a key hardware choice between tunable power dividers and simpler RF switches at each interior port. While fixed equal-split dividers are inexpensive, they remain sensitive to degenerate port spacings. To balance hardware simplicity and transmission flexibility, three operating protocols have been developed to control interior port feeding (Fig.~\ref{fig:protocols})~\cite{protocols}:

\begin{figure}[!ht]
  \centering
  \includegraphics[width=0.96\linewidth]{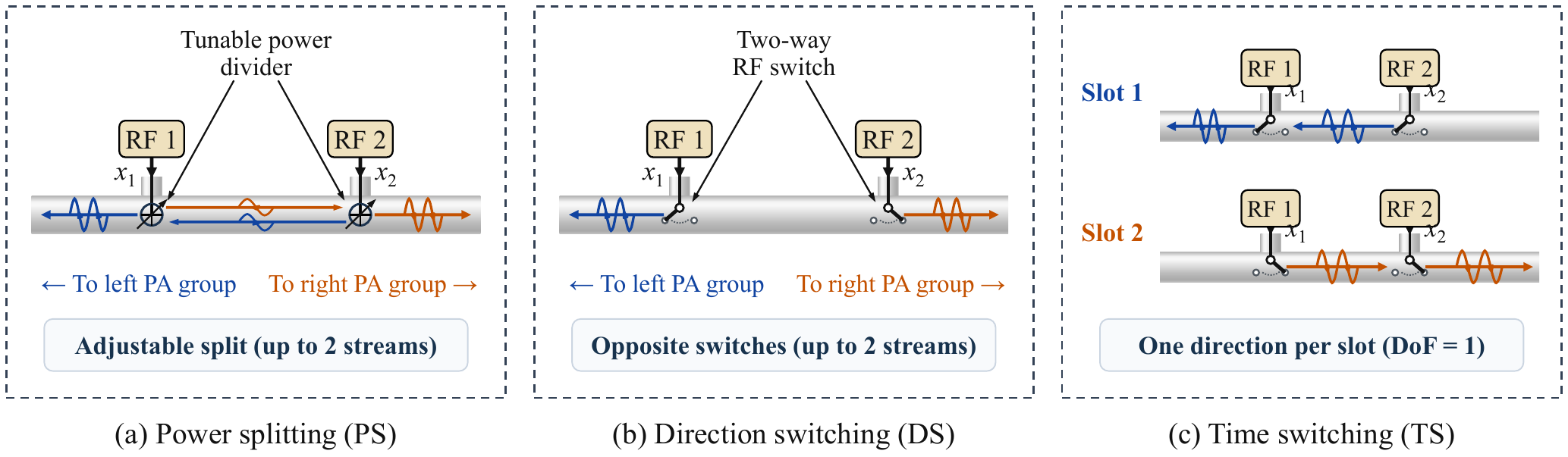}
  \caption{Three operating protocols for two-port C-PASS~\cite{protocols}: (a) power splitting (PS) via tunable power dividers; (b) direction switching (DS) via per-port RF switches; (c) time switching (TS) across unidirectional time slots.}
  \label{fig:protocols}
\end{figure}

\begin{itemize}
  \setlength{\itemsep}{2.5pt}
  \setlength{\parskip}{0pt}
  \item \textbf{Power Splitting (PS) (Fig.~\ref{fig:protocols}(a)):} Each port uses a tunable power divider to split its signal between the left and right branches in continuously adjustable ratios, offering full analog flexibility for up to two spatial streams.
  \item \textbf{Direction Switching (DS) (Fig.~\ref{fig:protocols}(b)):} Each port replaces the tunable divider with a simple two-way RF switch. Directing port~1 to the left and port~2 to the right sends $x_1$ and $x_2$ straight to separate PA groups in the same time slot, avoiding spacing degeneracy while maintaining two concurrent streams.
  \item \textbf{Time Switching (TS) (Fig.~\ref{fig:protocols}(c)):} Both RF switches point in the same direction together, serving the left PA group in one sub-slot and the right group in the next, which concentrates all transmit power onto one branch at a time ($\mathrm{DoF} = 1$).
\end{itemize}

A key practical takeaway is that pairing these simple feeding circuits with baseband digital precoding dramatically lowers hardware requirements~\cite{original,generalized,protocols}. Because digital precoding handles most of the beamforming and interference suppression, DS with simple RF switches achieves nearly the same multi-stream performance as tunable PS dividers~\cite{protocols}. Similarly, in multi-port waveguides, using fixed equal-split dividers or simplified PA positioning via meter-scale placement near users and centimeter-scale adjustment causes only a minor rate loss, whereas neglecting digital precoding leads to a sharp drop~\cite{generalized}. Practical C-PASS prototypes can therefore rely on simple RF switches or passive equal-split dividers together with baseband digital precoding, rather than costly tunable microwave circuits.

\section{Performance Highlights: Multi-Stream Scaling on a Single Waveguide}

\begin{figure}[!ht]
  \centering
  \includegraphics[width=\linewidth]{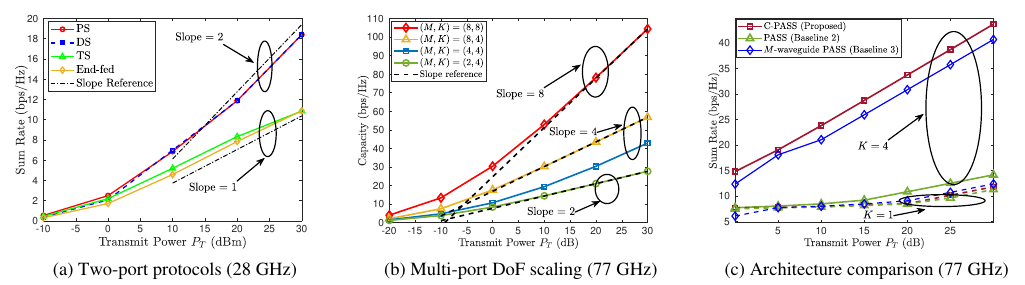}
  \caption{Simulated performance of C-PASS: (a) two-user sum rate versus transmit power $P_T$ (dBm) at 28~GHz with ten PAs per branch on the center-fed guide and ten PAs on the end-fed baseline; (b) multi-port channel capacity versus transmit power index $P_T$ (dB) along a $100$~m lossy waveguide at 77~GHz across $(M,K)$ feed-and-user pairs; (c) multiuser sum-rate comparison at 77~GHz ($M=4$) against one end-fed waveguide (Baseline~2, five PAs) and four parallel end-fed waveguides (Baseline~3, one PA each) for $K=1$ and $K=4$ users. Adapted from~\cite[Figs.~3 and~8]{generalized} and~\cite[Fig.~4]{protocols}.}
  \label{fig:results}
\end{figure}

Turning from architectural principles and feeding protocols to quantitative evidence, Fig.~\ref{fig:results} compiles representative link-level simulation results~\cite{generalized,protocols}. These results verify three key claims from the preceding sections: the near-optimal rate of simple RF switching under DS, the multi-stream capacity scaling of distributed feeding along a lossy waveguide, and the ability of a single C-PASS waveguide to rival parallel end-fed layouts.

In the basic two-port, two-user setup of Fig.~\ref{fig:results}(a), simple RF switches under DS nearly match tunable PS dividers across moderate and high transmit power~\cite{protocols}. At low transmit power, TS remains competitive by concentrating all power onto one branch at a time. Once the signal-to-noise ratio (SNR) rises, PS and DS both climb along the doubled slope ($\mathrm{Slope} = 2$), while TS and end-fed PASS stay on the single-stream slope ($\mathrm{Slope} = 1$). Multi-port tests in~\cite{protocols} point to the reason: PS holds a clear lead under random precoding, while joint digital precoding removes almost the entire gap between switches and tunable dividers. Equal-antenna comparisons in~\cite{original} show the same doubled slope.

Scaling this low-complexity design beyond two streams leads to distributed multi-port waveguides with fixed equal-split dividers, shown in Fig.~\ref{fig:results}(b)~\cite{generalized}. Moving from $(M,K) = (4,4)$ to $(8,4)$ adds extra feed ports without adding users, lifting capacity across all transmit powers through shorter guided paths while keeping the high-SNR slope fixed at $4$ because four single-antenna users can support at most four streams. Matching eight users to all eight feeds in $(8,8)$ raises the slope to $8$, confirming the $\mathrm{DoF} = \min\{M, K\}$ scaling law across $(2,4)$, $(4,4)$, and $(8,8)$ even on a long lossy guide.

That $\min\{M, K\}$ scaling directly explains the baseline comparison in Fig.~\ref{fig:results}(c)~\cite{generalized}. With one user ($K = 1$), a single stream is enough, so an end-fed waveguide, four parallel end-fed waveguides, and a four-feed C-PASS waveguide give nearly the same rate. With four users ($K = 4$), the single end-fed guide rises slowly under its rank-one ceiling, whereas one four-feed C-PASS guide delivers roughly three times its sum rate at high power and slightly outperforms four parallel end-fed guides under equal total transmit power. Because interior feeds sit closer to nearby PAs than a terminal port does, higher waveguide attenuation widens this single-cable gain further~\cite{generalized}.

\section{6G Application Scenarios and Future Outlook}

\looseness=-1 By enabling scalable multiuser spatial multiplexing on a passive waveguide with low-complexity feeding hardware, C-PASS reshapes the conventional trade-off between lightweight infrastructure and high-capacity wireless access. Moving this paradigm from link-level promise to practical 6G networks requires both identifying the deployment environments suited to multi-stream delivery and addressing the key wideband, channel, and hardware challenges ahead.

\subsection{Emerging 6G Deployment Scenarios for C-PASS}
C-PASS applies across indoor, industrial, and public 6G environments with high-rate users spread across separated zones, as illustrated for a multi-room corridor in Fig.~\ref{fig:deployment}. By routing lightweight passive waveguides along ceilings and overhead structures, interior feeds upgrade this simple infrastructure from single-stream coverage to concurrent multiuser access. Across increasingly demanding propagation and service regimes, practical 6G deployments span three complementary scenarios:

\begin{figure}[!ht]
  \centering
  \includegraphics[width=0.92\linewidth]{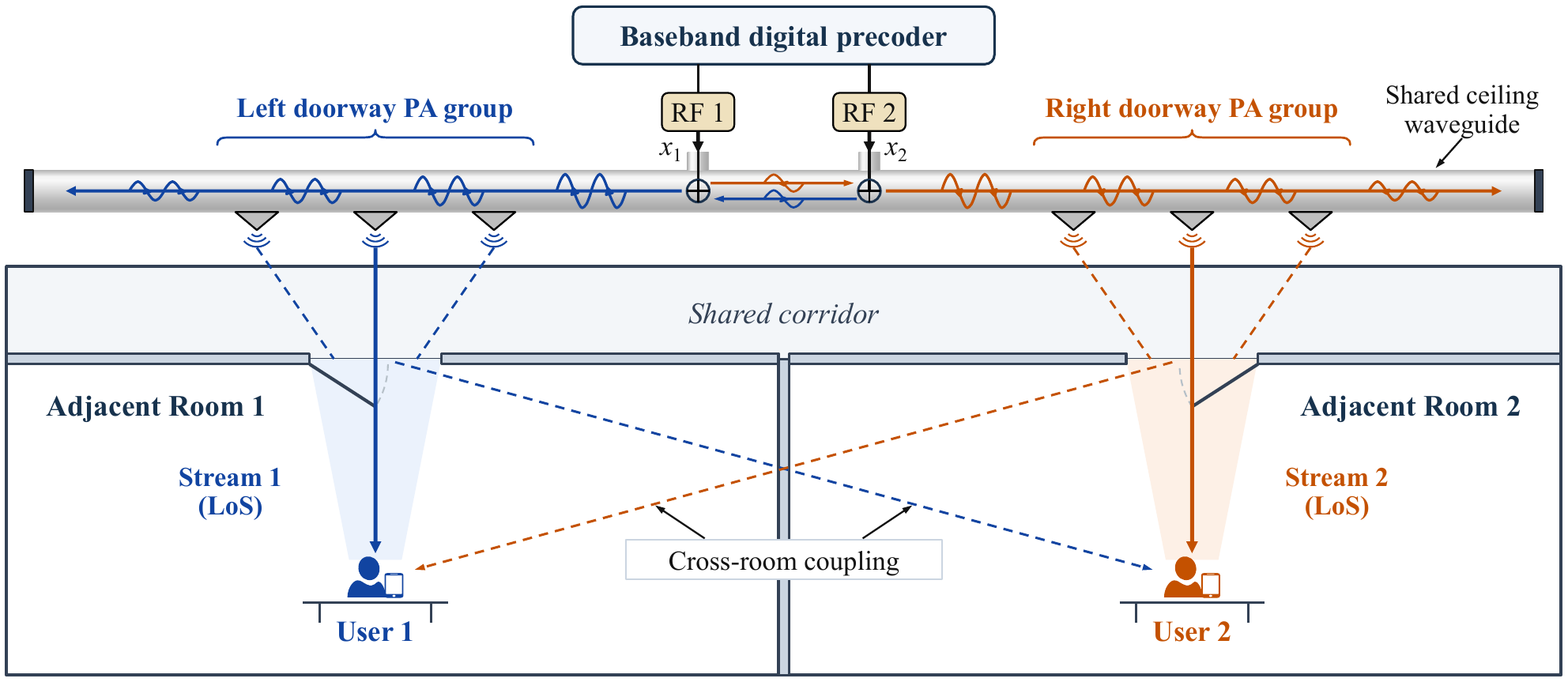}
  \caption{Multi-room indoor access along a shared ceiling corridor waveguide. Driven by a baseband digital precoder, bidirectional interior feeds excite doorway PA groups to deliver concurrent LoS streams to adjacent rooms while managing cross-room coupling.}
  \label{fig:deployment}
\end{figure}

\begin{itemize}
  \setlength{\itemsep}{3pt}
  \setlength{\parskip}{0pt}
  \item \textbf{Partitioned Indoor Spaces:} In multi-room offices and conference venues, conventional access requires separate active units per room, and end-fed PASS can bring corridor coverage to both doors with only one stream. C-PASS uniquely turns a shared ceiling waveguide into a multi-room access link that serves adjacent rooms concurrently without per-room radio heads. By pairing quasi-static doorway PAs with baseband digital precoding and fast port switching, it suppresses cross-room coupling under well-conditioned channels and falls back to single-stream or time-shared delivery when traffic turns one-sided.
  \item \textbf{Open Obstructed Industrial Spaces:} In automated factories, metallic machinery and cranes shadow fixed millimeter-wave (mmWave) arrays, while long assembly aisles expose end-fed waveguides to heavy cumulative attenuation and single-stream bottlenecks. Interleaved interior feeds give C-PASS a dual advantage: they keep guided paths short to preserve link margin and deliver concurrent streams to multiple robotic cells and automated guided vehicles. At high frequencies, the multi-meter overhead aperture also places nearby devices inside the radiative near field~\cite{cui_nf}, adding spherical-wave distance separation for robots aligned along the same aisle.
  \item \textbf{Wide-Area Public Venues and Sensing:} Across airport concourses, rail stations, aircraft cabins, and data-center aisles, C-PASS scales concurrent multi-zone capacity without dense active radio deployments or heavy parallel cabling. Equally important, its interior ports uniquely enable bidirectional sensing: wireless echoes coupled back through PAs from opposite sides of the guide can be captured and separated for indoor localization and integrated sensing and communications (ISAC), with interior receive-port spacing governing separation stability much as transmit spacing governs downlink rank~\cite{uplink_sensing}.
\end{itemize}

\subsection{Open Challenges and Research Outlook}
The deployment scenarios above illustrate the versatility of C-PASS across partitioned rooms, industrial aisles, and dual-function sensing venues. Most existing analyses, however, still rely on narrowband carriers, idealized port circuits, quasi-static downlink channels, and linear waveguide geometries. Turning these 6G deployment scenarios into practical C-PASS systems therefore requires addressing open challenges across three layers, from wideband waveguide hardware and dynamic over-the-air channels to two-way network operation:

\begin{itemize}
  \setlength{\itemsep}{3pt}
  \setlength{\parskip}{0pt}
  \item \textbf{Wideband Dispersion and Multiport Hardware Calibration:} The inter-port phase analysis above considers a single carrier frequency, whereas 6G mmWave links span wide bandwidths. Because physical port spacings and multi-meter PA coordinates are fixed while $\lambda_g$ varies with frequency, multicarrier signals experience both inter-port phase drift across subcarriers and guided-wave beam squint across series-fed PA groups. Practical dividers, RF switches, and terminations also introduce insertion loss, finite port isolation, and residual reflections, calling for multiport scattering-parameter calibration paired with wideband digital precoding.
  \item \textbf{Over-the-Air Channel Conditioning and Testbed Validation:} Even on a calibrated waveguide, strong received power in adjacent rooms does not guarantee two usable spatial streams if corridor reflections make user channel vectors nearly proportional. In an over-the-air corridor testbed, calibrating the feed network separately and sweeping subcarriers to track channel singular values under pedestrian motion will quantify the practical balance between multi-stream multiplexing and single-stream fallback, validating slow quasi-static PA placement paired with fast electronic switch and precoder updates.
  \needspace{6\baselineskip}
  \item \textbf{Bidirectional Uplink, Duplexing, and Two-Dimensional Waveguide Scaling:} Full two-way wireless access requires multiuser uplink reception and reliable duplexing, as waves coupled from simultaneously transmitting users travel inward from both directions toward the interior ports. Key open problems include designing time-division duplexing switch schedules that preserve uplink-downlink reciprocity under DS, isolating direct in-guide leakage between transmit and receive ports during single-waveguide ISAC~\cite{uplink_sensing}, and extending linear waveguides into switched two-dimensional ceiling grids for broader area coverage~\cite{survey}.
\end{itemize}

\section{Conclusion}

This article has reviewed recent advances in C-PASS for 6G wireless networks, an architecture developed to break the fundamental single-stream DoF bottleneck of conventional end-fed PASS. By relocating RF feed ports into the waveguide interior for bidirectional wave injection and interleaving distributed feeds across PA groups, C-PASS enables separate antenna groups to radiate distinct signal combinations on a single continuous waveguide. Practical operating protocols (PS, DS, and TS) paired with baseband digital precoding further allow simple RF switches or passive equal-split dividers to capture nearly the full multi-stream gain without costly tunable microwave circuits. Representative link-level evaluations confirm that spatial multiplexing scales with the numbers of feeds and users, allowing a single multi-feed C-PASS waveguide to rival or surpass parallel end-fed layouts, particularly under waveguide attenuation. More broadly, these advances establish feeding-interface design as an additional dimension of flexibility within the PASS framework, encompassing conventional unidirectional end-fed PASS as a special case while retaining its lightweight deployment appeal. Looking ahead, continued progress in wideband multiport calibration, dynamic over-the-air testbed validation, bidirectional uplink reception, and two-dimensional waveguide grids will help bring C-PASS into practical multiuser communications and integrated sensing across future 6G indoor, industrial, and public networks.

\vspace{4pt}
\needspace{5\baselineskip}
\begingroup
\small
\urlstyle{same}

\endgroup


\begin{thebibliography}{99}
  \bibitem{wu_ris}
  Q. Wu and R. Zhang, ``Towards smart and reconfigurable environment: Intelligent reflecting surface aided wireless network,'' \emph{IEEE Commun. Mag.}, vol. 58, no. 1, pp. 106--112, Jan. 2020, doi: \href{https://doi.org/10.1109/MCOM.001.1900107}{10.1109/MCOM.001.1900107}.

  \bibitem{zhu_ma}
  L. Zhu, W. Ma, and R. Zhang, ``Movable antennas for wireless communication: Opportunities and challenges,'' \emph{IEEE Commun. Mag.}, vol. 62, no. 6, pp. 114--120, June 2024, doi: \href{https://doi.org/10.1109/MCOM.001.2300212}{10.1109/MCOM.001.2300212}.

  \bibitem{docomo}
  NTT DOCOMO, ``5G evolution and 6G---HAPS, metasurface lens and pinching antenna,'' MWC 2021 technology exhibit, 2021. [Online]. Available: \url{https://www.docomo.ne.jp/english/info/media_center/event/mwc21/contents/exhibits06/} (accessed Dec. 19, 2026).

  \bibitem{docomojournal}
  A. Fukuda, H. Yamamoto, H. Okazaki, Y. Suzuki, and K. Kawai, ``Pinching antenna---Using a dielectric waveguide as an antenna,'' \emph{NTT DOCOMO Tech. J.}, vol. 23, no. 3, pp. 5--12, Jan. 2022. [Online]. Available: \url{https://www.docomo.ne.jp/english/binary/pdf/corporate/technology/rd/technical_journal/bn/vol23_3/vol23_3_002en.pdf} (accessed Dec. 19, 2026).

  \bibitem{ding_pass}
  Z. Ding, R. Schober, and H. V. Poor, ``Flexible-antenna systems: A pinching-antenna perspective,'' \emph{IEEE Trans. Commun.}, vol. 73, no. 10, pp. 9236--9253, Oct. 2025, doi: \href{https://doi.org/10.1109/TCOMM.2025.3555866}{10.1109/TCOMM.2025.3555866}.

  \bibitem{overview}
  Y. Liu, Z. Wang, X. Mu, C. Ouyang, X. Xu, and Z. Ding, ``Pinching-antenna systems: Architecture designs, opportunities, and outlook,'' \emph{IEEE Commun. Mag.}, vol. 64, no. 1, pp. 190--196, Jan. 2026, doi: \href{https://doi.org/10.1109/MCOM.001.2500037}{10.1109/MCOM.001.2500037}.

  \bibitem{survey}
  Y. Liu \emph{et al.}, ``A survey of pinching-antenna systems (PASS),'' \emph{IEEE Commun. Surveys Tuts.}, early access, Sept. 2026, doi: \href{https://doi.org/10.1109/COMST.2026.3731727}{10.1109/COMST.2026.3731727}.

  \bibitem{original}
  X. Gan and Y. Liu, ``C-PASS: Center-fed pinching antenna system,'' \emph{IEEE Wireless Commun. Lett.}, vol. 15, pp. 3496--3500, 2026, doi: \href{https://doi.org/10.1109/LWC.2026.3699809}{10.1109/LWC.2026.3699809}.

  \bibitem{generalized}
  X. Gan and Y. Liu, ``Center-fed pinching antenna system (C-PASS): Modeling, analysis, and beamforming design,'' \emph{IEEE Trans. Wireless Commun.}, vol. 25, pp. 21911--21925, 2026, doi: \href{https://doi.org/10.1109/TWC.2026.3718454}{10.1109/TWC.2026.3718454}.

  \bibitem{protocols}
  X. Gan and Y. Liu, ``Center-fed pinching antenna system (C-PASS) aided wireless communications,'' \emph{IEEE Trans. Commun.}, vol. 74, pp. 13484--13499, 2026, doi: \href{https://doi.org/10.1109/TCOMM.2026.3726747}{10.1109/TCOMM.2026.3726747}.

  \bibitem{powermodel}
  X. Xu, X. Mu, Z. Wang, Y. Liu, and A. Nallanathan, ``Pinching-antenna systems (PASS): Power radiation model and optimal beamforming design,'' \emph{IEEE Trans. Commun.}, vol. 74, pp. 2160--2175, 2026, doi: \href{https://doi.org/10.1109/TCOMM.2025.3636083}{10.1109/TCOMM.2025.3636083}.

  \bibitem{modeling}
  Z. Wang, C. Ouyang, X. Mu, Y. Liu, and Z. Ding, ``Modeling and beamforming optimization for pinching-antenna systems,'' \emph{IEEE Trans. Commun.}, vol. 73, no. 12, pp. 13904--13919, Dec. 2025, doi: \href{https://doi.org/10.1109/TCOMM.2025.3621049}{10.1109/TCOMM.2025.3621049}.

  \bibitem{cui_nf}
  M. Cui, Z. Wu, Y. Lu, X. Wei, and L. Dai, ``Near-field MIMO communications for 6G: Fundamentals, challenges, potentials, and future directions,'' \emph{IEEE Commun. Mag.}, vol. 61, no. 1, pp. 40--46, Jan. 2023, doi: \href{https://doi.org/10.1109/MCOM.004.2200136}{10.1109/MCOM.004.2200136}.

  \bibitem{uplink_sensing}
  C. Yu, X. Gan, B. Ai, Y. Liu, and W. Chen, ``Center-fed pinching antenna system for uplink environment sensing,'' \emph{IEEE Wireless Commun. Lett.}, vol. 15, pp. 5348--5352, 2026, doi: \href{https://doi.org/10.1109/LWC.2026.3727453}{10.1109/LWC.2026.3727453}.
\end{thebibliography}
\end{document}